\documentclass[aps,pra,reprint,amsmath,amssymb,superscriptaddress,longbibliography]{revtex4-2}
\usepackage{color,graphicx,float,hyperref,stackengine,braket,bm,mathtools,calc,float,eqnarray,tikz,ragged2e,soul,stackengine,ulem}

\def\ds{\displaystyle}

\begin{document}

\title{Destruction of Anderson localization by Kerr nonlinearity in non-Hermitian disordered lattices}

\author{Burcu \surname{Yılmaz}}
\affiliation{Department of Physics, Bilkent University, Ankara 06800, Türkiye}
\author{Cem \surname{Yuce}}
\affiliation{Department of Physics, Eskisehir Technical University, Eskisehir 26555, Türkiye}
\author{Ceyhun \surname{Bulutay}}
 \email{bulutay@fen.bilkent.edu.tr}
\affiliation{Department of Physics, Bilkent University, Ankara 06800, Türkiye}

\date{\today}
\begin{abstract}
Weak Kerr-type nonlinearity is known to destroy Anderson localization in Hermitian disordered lattices, leading to the spreading of initially localized wave packets. However, the interplay of disorder, nonlinearity, and asymmetric transport in non-Hermitian systems remains largely unexplored. Here, we investigate this question using a nonlinear Hatano–Nelson model with onsite disorder. Starting from an Anderson-localized regime in the linear limit, we examine the time evolution of an initially localized excitation. While the linear system exhibits saturation of the second moment, confirming localization, the introduction of nonlinearity leads to unbounded growth, with a subdiffusive regime followed by super-ballistic spreading, signaling delocalization. Alongside the second moment, higher-order moments reveal that nonlinear spreading in the non-Hermitian system is accompanied by a significant reshaping of the wave packet, reflecting the interplay between asymmetric transport and interaction-induced mode coupling. Our results demonstrate that nonlinearity not only destroys Anderson localization but also qualitatively modifies the structure of the evolving wave packet in non-Hermitian disordered lattices.
\end{abstract}

\maketitle

\section{Introduction}
Anderson localization is a fundamental transport phenomenon in disordered classical and quantum systems. In one-dimensional Hermitian lattices with onsite disorder, all eigenstates are exponentially localized, leading to suppression of long-range transport \cite{anderson1958,Abrahams1979}.
As a result, an initially localized wave packet remains spatially confined. This behavior is captured by the standard disordered tight-binding model, 
and has been directly observed in photonic lattices
and ultracold atomic gases in both quasi-periodic 
and truly random disordered potentials \cite{schwartz2007,roati2008,billy2008}. The introduction of nonlinearity alters this picture. In Hermitian disordered lattices with Kerr-type interactions, nonlinear mode coupling disrupts the interference mechanism responsible for Anderson localization and enables resonant energy exchange between localized modes. As a result, even weak nonlinearity can induce a slow but sustained expansion of an initially localized wave packet, typically characterized by subdiffusive dynamics. Although the ultimate asymptotic fate of this spreading remains an open question, it is well established that nonlinear interactions can strongly weaken or destroy Anderson localization on experimentally and numerically accessible time scales \cite{Pikovsky2008,Shepelyansky1993,Flach2009,skokos2010,krivolapov2010,laptyeva2010,michaely2012}.

More recently, growing interest has been directed to non-Hermitian lattice systems,
where gain, loss, or non-reciprocal couplings invalidate many concepts inherited
from Hermitian quantum mechanics.
A paradigmatic example is the Hatano-Nelson model, which features asymmetric hopping amplitudes \cite{hatano1996,hatano1997}.
In such systems, non-reciprocity gives rise to the non-Hermitian skin effect (NHSE),
whereby an extensive number of eigenstates accumulate near one boundary under open boundary conditions (OBC) \cite{kunst2018,yao2018},
as well as size-dependent Anderson transition \cite{burcu2024}. This asymmetric transport has no direct Hermitian counterpart and fundamentally alters both spectral and dynamical properties. Nonlinearity introduces an additional layer of complexity in non-Hermitian lattices. Recent works have demonstrated that nonlinear interactions can generate or reshape skin modes and, more broadly, give rise to a variety of nonlinear phenomena in non-Hermitian and topological systems, including nonlinear NHSE \cite{zhu2022,kawabata2025,Hamanaka2026,wu2025nonlinearity,manda2024skin,manda2026,wang2025,lo2025,cem2026_qst}, skin and edge solitons \cite{komis2023skin,kokkinakis2026selftrapping,castro2024solitons}, self-induced or amplitude-dependent nonreciprocity \cite{yuce2021nonlinear,tombuloglu2020nonlinear,padlewski2025}, and related nonlinear/topological dynamical phenomena such as breathing, modulational, and extreme-wave behavior \cite{ezawa2022dynamical,zhang2023topological,simonian2024nonhermitian,ghaemi2024stable,sone2025transition,cemPRB2025,felski2025exceptional,sahin2025,longhi2025modulational,veenstra2025,cemPRB2026,manda2026,Tombulolu2025DiscreteEW}. In the presence of disorder, non-reciprocal transport competes with Anderson localization,
leading to a subtle interplay between directional drift associated with the NHSE and disorder-induced pinning.
Although the linear non-Hermitian disordered problem has been studied extensively \cite{hatano1996,hatano1997}, the combined effect of disorder, non-reciprocity, and nonlinear interactions remains much less understood.
In particular, it is not clear whether Kerr-type nonlinearity destroys Anderson localization
in non-Hermitian lattices in the same manner as in Hermitian systems or whether the presence of directional transport qualitatively transforms
the spreading dynamics.

In this work, we address this question by studying wave-packet dynamics
in a nonlinear Hatano-Nelson lattice with onsite disorder.
Starting from an initially localized excitation,
we analyze the long-time behavior using moment-based diagnostics.
We show that, while the linear non-Hermitian disordered system remains localized,
the introduction of Kerr-type nonlinearity leads to sustained spreading which is initially subdiffusive and later becomes super-ballistic.
At the same time, higher-order moments reveal that nonlinear delocalization
reshapes the asymmetric profile induced by non-reciprocal hopping.
Our results therefore clarify how disorder, nonlinearity, and non-Hermiticity
jointly determine transport in one-dimensional lattices.

\section{Model}

The linear Hatano-Nelson model describes a one-dimensional non-Hermitian tight-binding lattice with asymmetric hopping amplitudes between adjacent sites in the forward and backward directions, and a disordered onsite potential. In the clean (disorder-free) limit, this model exhibits an accumulation of all bulk eigenstates at one boundary under OBC due to NHSE. These states, known as skin states, are exponentially localized, and their localization lengths are independent of the system size. Moreover, they are strongly dependent on the boundary conditions, as they disappear when periodic boundary conditions are imposed. Introducing disorder leads to competition between the skin and Anderson localizations. Under weak disorder, skin states and Anderson-localized states coexist, whereas under strong disorder, the skin states disappear and only Anderson localized states remain. In other words, an Anderson transition occurs at a nonzero disorder strength, in contrast to the standard Hermitian 1D Anderson model, in which all states are localized for any finite disorder. 

\begin{figure}[t]
    \includegraphics[width=0.5\textwidth]{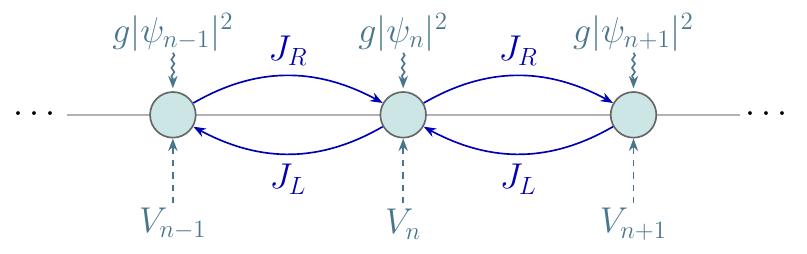}
    \caption{Schematic illustration of the Hatano-Nelson model with Kerr nonlinearity and on-site disorder. Each site $n$ has asymmetric nearest-neighbor hopping amplitudes $J_R$, $J_L$, an on-site disorder potential $V_n$, and a nonlinear on-site energy $g|\psi_n|^2$.}
  \label{fig:lattice-model}
\end{figure}

We generalize the Hatano-Nelson model by introducing Kerr-type nonlinearity. The cubic Kerr term in this nonlinear model adds an intensity-dependent correction to the onsite potential. The system is governed by the following equation as illustrated schematically in Fig.~\ref{fig:lattice-model} (${n=1,2,...,N}$), 
\begin{equation}
i \frac{d\psi_n}{dt}
= J_L~ \psi_{n+1} +J_R ~\psi_{n-1} +  V_n~ \psi_n
+ g |\psi_n|^2 \psi_n ,
\label{eq:model}
\end{equation}
where $\psi_n$ denotes the time-dependent complex field amplitude at lattice site $n$, $J_L$ and $J_R$ are the asymmetric hopping amplitudes to the left and right, respectively, $V_n$ are real-valued, zero-mean random onsite potentials uniformly distributed within the interval ${[-W/2,\, W/2]}$, with $W$ denoting the disorder strength, and ${g>0}$ is the strength of the focusing nonlinearity. It is worth noting that, projections onto linear eigenstates are of limited relevance in the strongly nonlinear disordered regime, where delocalization occurs and the dynamics cannot generally be represented by superpositions of nonlinear stationary solutions \cite{manda2024skin}.

We consider the regime of sufficiently strong disorder where the disorder strength $W$ exceeds the critical value for the Anderson transition in the corresponding linear system ${g=0}$. We make sure that in the absence of nonlinearity all eigenstates are Anderson‑localized and an initially localized wave packet remains confined. We then study the time evolution of an initially localized wave packet to investigate whether Anderson localization persists or is dynamically destroyed in the presence of nonlinearity. The key question is whether the nonlinear term induces self-trapping that contributes to the localization, or rather delocalizes the wave packet despite the strong disorder. We start with a single-site excitation at lattice site $n_0$
\begin{equation*}
\psi_n(0) = \delta_{n,n_0},
\end{equation*}
where $N\gg n_0\gg1$ to avoid boundary effects.

In the case of delocalization, the wave packet spreads preferentially in one direction rather than expanding uniformly in both directions due to $J_L\neq J_R$. Therefore, to quantify directional transport induced by non-reciprocal hopping, we use the displacement of the center of mass from the initial site 
\begin{equation}
\Delta(t) = \sum_{n=1}^N (n-n_0)\, \rho_n(t),
\label{eq:com}
\end{equation}
where $\ds{\rho_n(t) = \frac{|\psi_n(t)|^2}{\sum_m |\psi_m(t)|^2}}$ is the normalized density. This quantity measures the shift of the wave packet induced by the asymmetric hopping.  A nonzero ${\Delta(t)}$ implies a bias, and its growth with time indicates persistent directional motion.

While $\Delta(t)$ characterizes biased motion, it does not provide information about the spatial extent of the distribution. To distinguish spreading from center-of-mass motion, higher central moments of the normalized density can be used. The $k$-th central moment is defined as
\begin{equation}
\mu_k(t) = \sum_{n=1}^N  \Big(n - \bar n(t)\Big)^k \rho_n(t),
\qquad k = 2, 3, 4 .
\label{eq:moments}
\end{equation}
where $\ds{\bar n(t)= \sum_{n=1}^N n \, \rho_n(t)}$ is the instantaneous mean position. The second moment $\mu_2(t)$ serves as the primary diagnostic of localization or delocalization, since it measures the wave-packet width independently of directional drift. In a localized regime, $\mu_2(t)$ saturates at long times, whereas growth signals delocalization. The third and fourth moments characterize the shape of the distribution. The third moment $\mu_3(t)$ measures left-right asymmetry of the wave-packet profile (zero for a perfectly symmetric distribution), while the fourth moment $\mu_4(t)$ quantifies the relative weight of the distribution tails. For a single-site excitation, the third and fourth central moments are ${\mu_3=\mu_4=0}$ at $t=0$, since all probability is concentrated at a single site. However, they change in time as the wave packet starts to occupy other lattice sites.

Since higher-order moments scale with $\mu_2(t)$, their raw values can increase trivially as the wave packet spreads. To extract genuine shape information, we therefore consider the standardized moments,
namely the skewness, $\gamma_1(t)$ and excess kurtosis, {$\gamma_2(t)$,
\begin{equation}
\gamma_1(t) = \frac{\mu_3(t)}{\mu_2(t)^{3/2}},
\qquad
\gamma_2(t) = \frac{\mu_4(t)}{\mu_2(t)^2} - 3.
\label{eq:standardized}
\end{equation}
In the remainder, we will simply refer to $\gamma_2$ as kurtosis.
These dimensionless quantities allow us to track asymmetry and tail behavior free from the overall width. For example, a Gaussian distribution has $\gamma_1 = 0$ and $\gamma_2 = 0$. Deviations from these values indicate non-Gaussian features, such as long tails or asymmetry, which are crucial for understanding the interplay between nonlinearity, disorder, and non-reciprocal hopping. We should note that, as will be demonstrated in our results below, this $\mu_2(t)$ normalization leads to some nonmonotonic $\gamma_1(t)$ and $\gamma_2(t)$ behavior at early times when the distribution starts from a vanishing variance under single-site excitation.

As a complementary, moment-independent measure of localization, we also use the inverse participation ratio (IPR) \cite{Skipetrov2018},
\begin{equation}
\mathrm{IPR}(t)=\sum_{n=1}^{N}\rho_n(t)^2 .
\label{eq:ipr}
\end{equation}
Initially $\mathrm{IPR}(0)=1$ for a single-site excitation. A continuously decreasing $\mathrm{IPR}(t)$ indicates spreading, whereas a persistent plateau indicates localization.}

\begin{figure}[t]
    \centering
    \includegraphics[width=7.5cm]{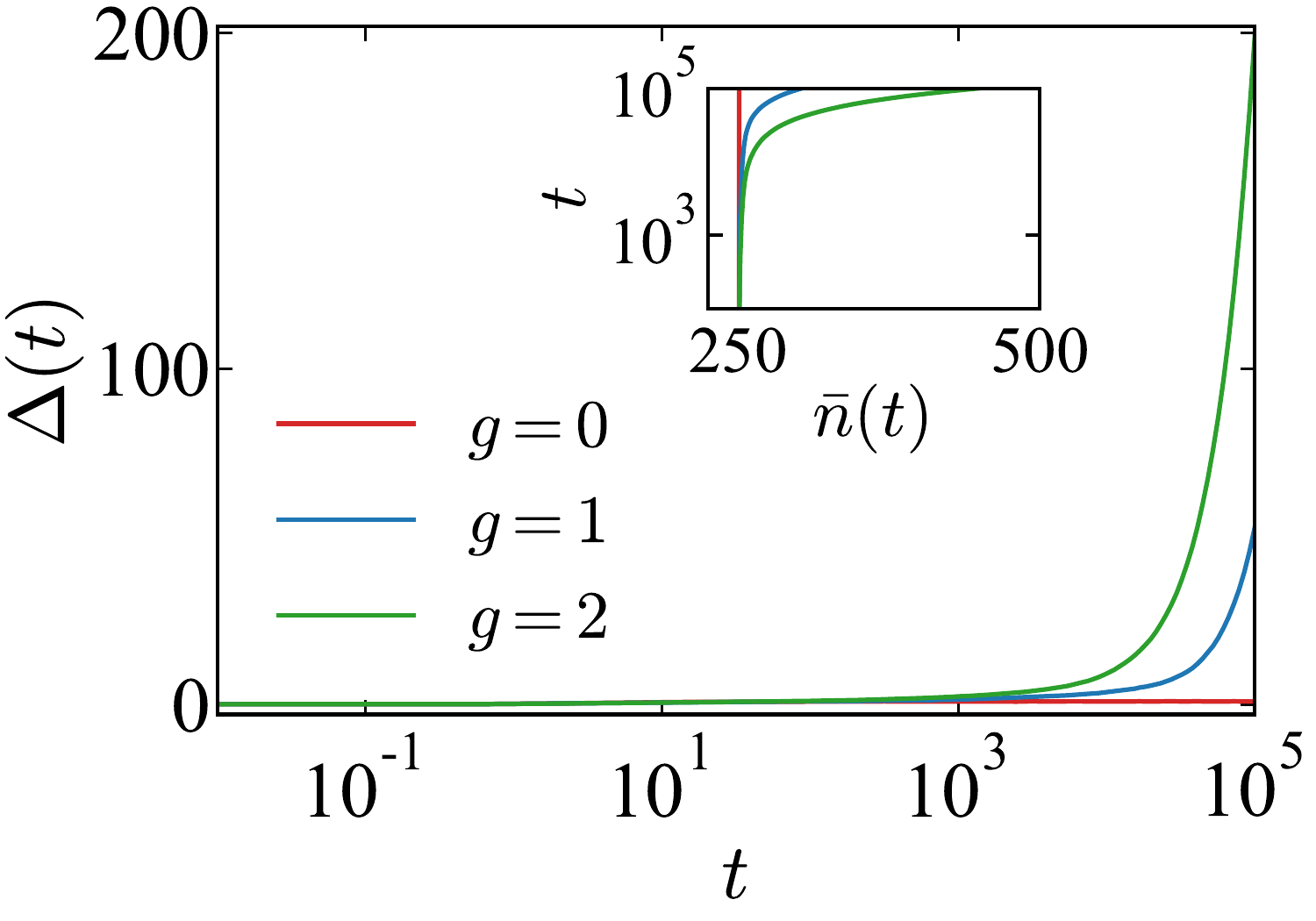}
    \caption{Average displacement $\Delta(t)$ for nonlinearities
    ${g=0,1,2}$ in a non-Hermitian disordered lattice with ${N=3000}$, ${J_R=1.0}$, ${J_L=0.9}$, and ${W=6.0}$.
    The results are averaged over ${R=1120}$
    disorder realizations, with the wave packet initially localized at
    $n_0=250$. Inset: time $t$ versus the mean position $\bar n(t)$,}
    \label{fig:center_of_mass}
\end{figure}

We perform numerical calculations over many disorder realizations using a symmetric second-order split-step scheme with analytical half-step evolution of the onsite disorder and Kerr terms, a Crank--Nicolson update of the nonreciprocal hopping, and a fixed time step $\Delta t=0.01$. For each disorder realization, we calculate the observables from the
evolving wave packet and then take their average over many realizations. We estimate pointwise $95\%$ confidence intervals for the mean second moment, IPR, skewness, and kurtosis using bootstrap resamples.  The interval at each time is given by the $2.5{\mathrm{th}}$ and $97.5{\mathrm{th}}$ percentiles of the resampled means. These intervals quantify uncertainty in the ensemble mean due to finite disorder sampling.

\section{Results and Discussion}

\begin{figure}[t]
    \centering
    \includegraphics[width=7.5cm]{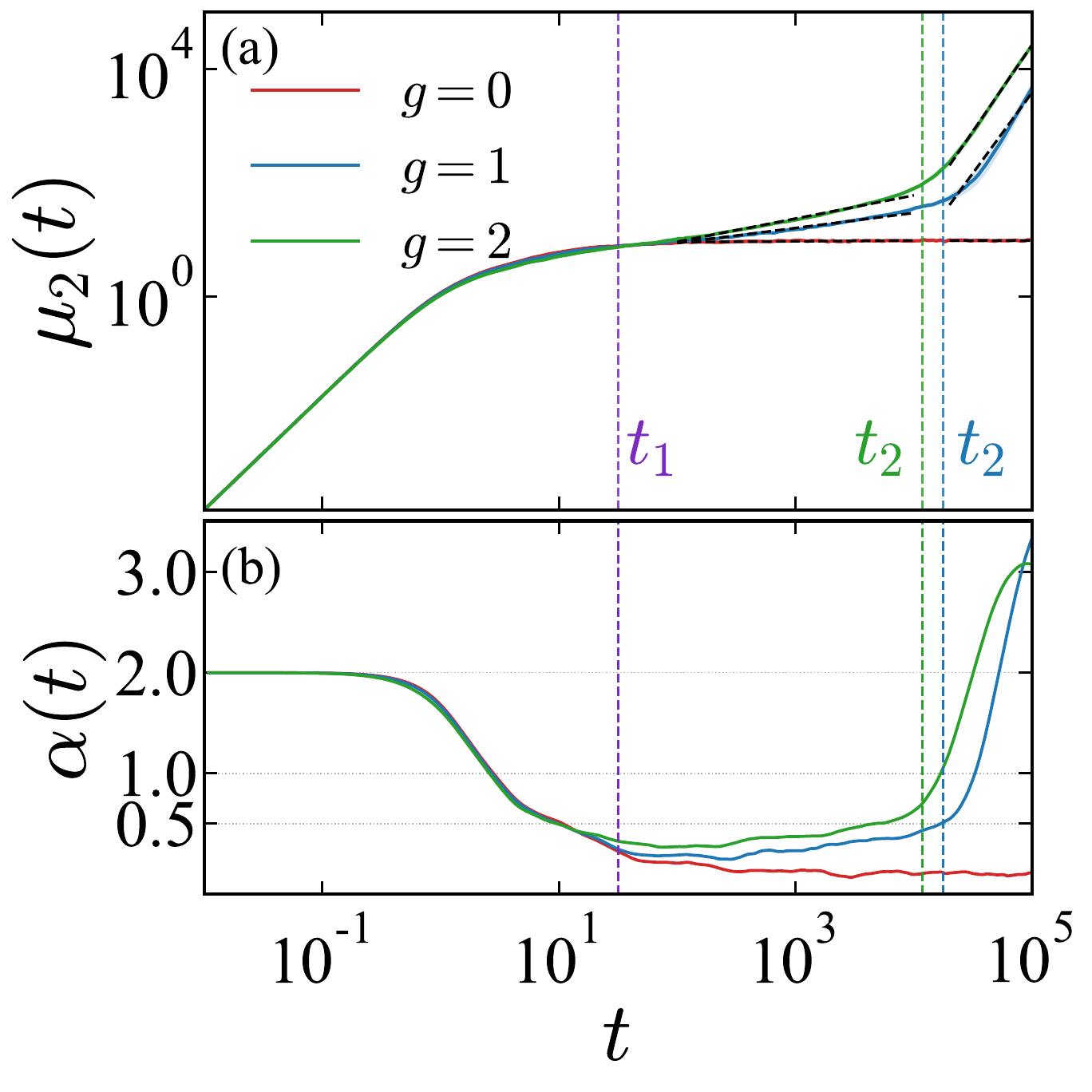}
    \caption{(a) $\mu_2(t)$ on a log--log scale averaged over $R=1120$ disorder realizations for the parameters of Fig.~\ref{fig:center_of_mass}. The purple vertical dashed line marks $t_1=31.6$. The blue and green dashed lines mark the fitted crossover time $t_2$ into the super-ballistic regime ($\alpha>2$). Black dashed lines are power-law fits $\mu_2\sim t^\alpha$ (see text). (b) Local slope $\alpha(t)=d\log_{10}\mu_2/d\log_{10} t$.  Dotted horizontal lines indicate $\alpha=0.5$ (subdiffusive), $1$ (diffusive), and $2$ (ballistic).}
    \label{fig:second_moment}
\end{figure}

\begin{figure}
    \centering
    \includegraphics[width=7.5cm]{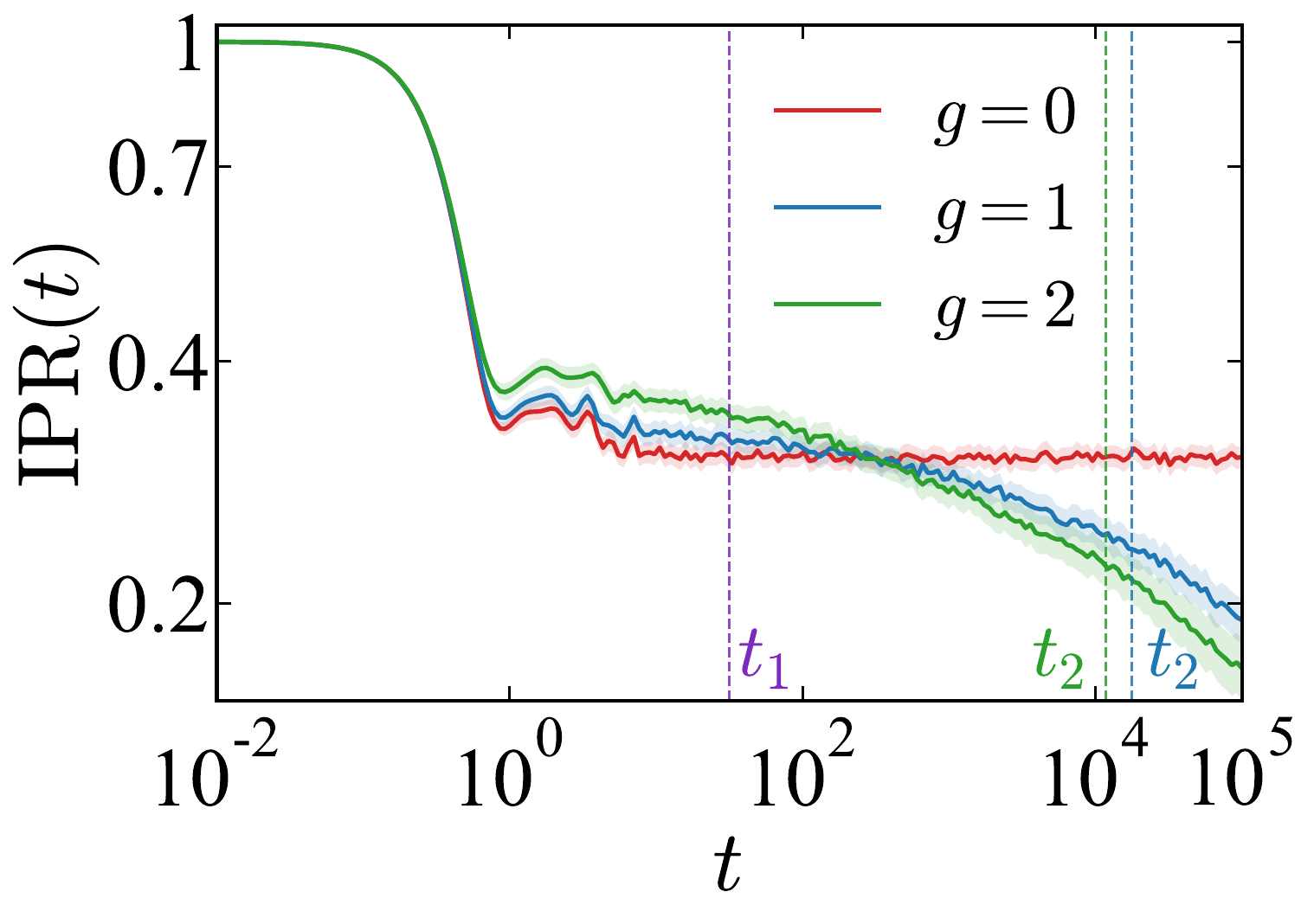}    
    \caption{Disorder-averaged $\mathrm{IPR}(t)$ for $g=0,1,2$, with the same parameters as in Fig.~\ref{fig:center_of_mass}. The shaded regions are $95\%$ bootstrap confidence intervals. Vertical dashed lines mark $t_1$ and $t_2$ as in Fig.~\ref{fig:second_moment}.}
    \label{fig:ipr}
\end{figure}

\begin{figure}
    \centering
    \includegraphics[width=8cm]{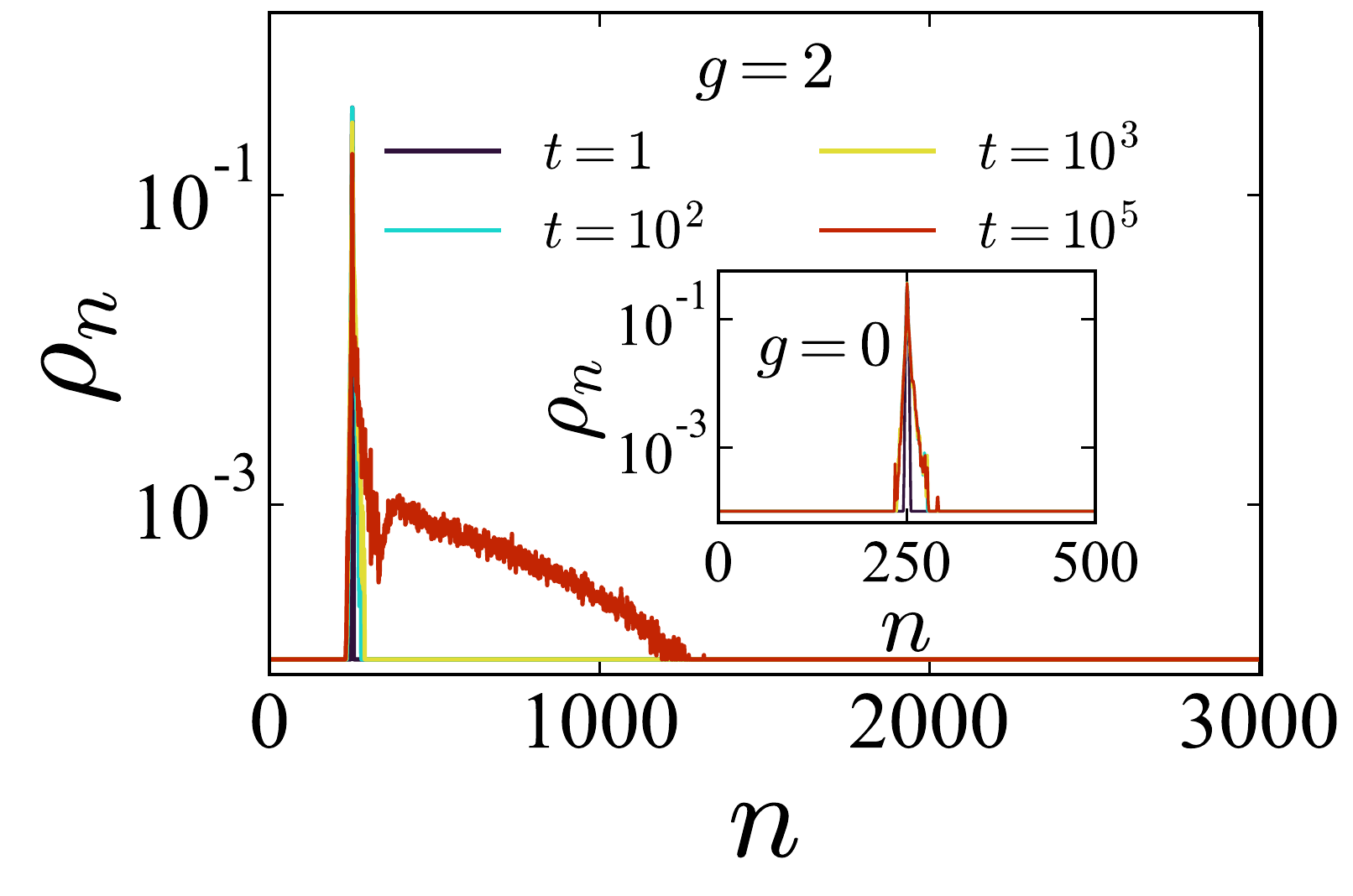}
    \caption{Density profiles $\rho_n(t)$, averaged over $R=1120$ disorder realizations, at $t=1, 10^2, 10^3, 10^5$ for $g=2$, with the same parameters as in Fig.~\ref{fig:center_of_mass}. Inset: the linear case $g=0$ using the same times, shown for $0\le n\le 500$.}
    \label{fig:snapshot-inset}
\end{figure}

We perform numerical analysis for ${J_R > J_L}$, where the NHSE induces directional pumping to the right. In the clean linear Hatano-Nelson model, ${W=g=0}$, an initially localized wave packet exhibits directional motion toward the right boundary \cite{Sebastian2020}. However, introducing strong disorder suppresses this funneling effect. Therefore, after a short transient displacement, the center of mass of the wave packet reaches saturation, as illustrated by the red curve in Fig.~\ref{fig:center_of_mass} at $n_0 \approx250$. This saturation behavior indicates that the system is dynamically in the Anderson localization regime. Adding nonlinearity to this system remarkably changes this behavior, as it destroys Anderson localization in dynamical sense and allows the wave packet to resume its directional motion. The underlying NHSE reveals itself when nonlinearity overcomes localization, and the wave-packet motion becomes directional. For $g=1$, the blue curve in Fig.~\ref{fig:center_of_mass} shows that the center of mass continues
to move to the right. Note that the focusing Kerr nonlinearity opposes localization, yet simultaneously contributes to disorder via an intensity‑dependent potential. Increasing the nonlinear strength further enhances this dynamical delocalization. As shown by the green curve in Fig.~\ref{fig:center_of_mass}, the case ${g=2}$  exhibits a noticeably stronger growth of the center of mass compared to the ${g=1}$. Nevertheless, as shown in the inset, the net center-of-mass displacement remains sufficiently far from the lattice boundaries even at $t\sim10^5$.

\begin{figure*}
    \centering
    \includegraphics[width=.75\linewidth]{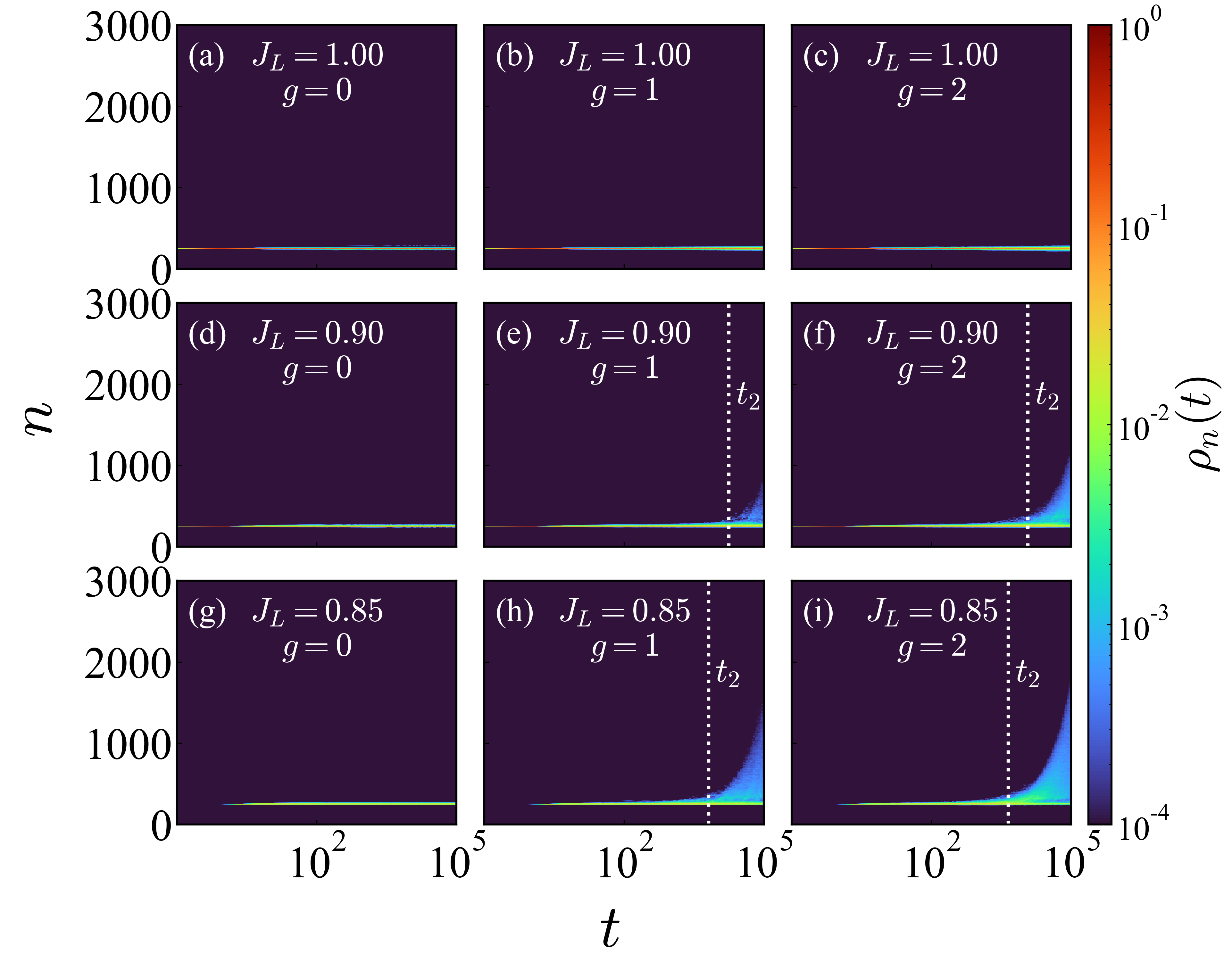}
    \caption{Two-dimensional density maps of $\rho_n(t)$ as a function of site $n$ and time $t$, averaged over $R=1120$ disorder realizations, for $N=3000$, $J_R=1.0$, $W=6.0$, and $n_0=250$. Rows: $J_L=1.00$ (Hermitian, a--c), $0.90$ (d--f), and $0.85$ (g--i). Columns: $g=0$, $1$, and $2$. White dotted lines mark $t_2$.}
    \label{fig:heatmap2d_compare}
\end{figure*}

The second moment is the primary measure of localization or delocalization and unlike the center of mass, it is insensitive to directional drift and reveals spatial spreading. Figure~\ref{fig:second_moment}(a) shows the second  moment $\mu_2(t)$ for $g=0,1,2$, averaged over many disorder realizations. At short times (${t \lesssim 10}$), both the linear (${g=0}$) and nonlinear (${g=1,2}$) systems exhibit ballistic expansion characterized by ${\mu_2(t)\sim t^2}$. After the initial excitation is relaxed over a few sites, the disorder takes over. In the linear case, it suppresses the growth and the second moment saturates due to Anderson localization. For $g=1,2$, $\mu_2(t)$ continues to increase through $t=10^5$: an intermediate subdiffusive regime is followed by faster spreading at later times, particularly for $g=2$. This persistent growth demonstrates the destruction of Anderson localization by nonlinear coupling. Although each sample exhibits strong fluctuations, the qualitative distinction between localized and delocalized dynamics remains robust, demonstrating that nonlinear delocalization is not a disorder-specific effect. 

To characterize the different spreading behaviors, Fig.~\ref{fig:second_moment}(b) shows the local logarithmic slope ${\alpha(t)=d\log_{10}\mu_2/d\log_{10} t}$, calculated from the averaged $\mu_2(t)$ curves in panel (a). We define $t_1$ as the first time at which the spread of the slopes, $\max_g\alpha(t)-\min_g\alpha(t)$, exceeds $0.10$. This gives $t_1=31.6$, which marks the first separation between the linear and nonlinear cases. For $t<t_1$, the slopes for $g=0,1,2$ follow nearly identical trajectories, reflecting a common Anderson-localized regime, so $t_1$ marks the onset of delocalization, at which the nonlinear dynamics depart from the linear ($g=0$) one. Beyond $t_1$, the nonlinear curves progressively separate from one another, showing that the strength of the nonlinearity determines how the wave packet evolves. In this regime we identify a second characteristic time, $t_2$, which, in contrast to the $g$-independent $t_1$, depends on $g$. It designates the second breakaway, into the super-ballistic regime ($\alpha>2$). From the fits, we obtain $t_2=1.74\times10^{4}$ for $g=1$ and $t_2=1.15\times10^{4}$ for $g=2$, while no crossover is detected for $g=0$. To quantify the two regimes, we fit power laws $\mu_2\sim t^\alpha$ over two fixed windows chosen to avoid the crossover region itself, $t\in[10^2,10^4]$ and $t\in[2\times10^4,10^5]$. For $g=0$ we find $\alpha=0.01$, consistent with localization. For $g=1$ we find $\alpha=0.28$ and $2.95$, and for $g=2$ we find $\alpha=0.42$ and $3.02$. The nonlinear cases thus evolve from a subdiffusive regime into a super-ballistic one beyond $t_2$. The super-ballistic behavior originates from the exponential growth of the wave-packet amplitude associated with the complex energy spectrum. As the amplitude grows, the Kerr nonlinear term becomes increasingly strong and eventually dominates over the disordered onsite potential, suppressing the influence of disorder on the dynamics.

IPR provides a complementary measure of wave-packet broadening. In the absence of nonlinearity, the averaged IPR approaches a finite plateau after an initial rapid decrease, as shown in Fig.~\ref{fig:ipr}. In the presence of nonlinearity, it continues to decrease up to $t=10^5$, with a more pronounced decline at later times, particularly beyond the respective $t_2$ crossovers. This behavior is consistent with the continued spreading indicated by the second moment. The averaged density profiles in Fig.~\ref{fig:snapshot-inset} show how this broadening develops in space for $g=2$. It is asymmetric, where a sharp peak remains near the initial site, while a broad tail progressively extends to the right. Note that, as shown in the inset, the profile for ${g=0}$ remains concentrated near the initial site. To visualize the effect of non-Hermiticity, Fig.~\ref{fig:heatmap2d_compare} plots the averaged two-dimensional density maps for $J_L=1.00$, $0.90$, and $0.85$. For $g=0$, the density remains concentrated near the initial site $n_0$ in all three cases. For $g\neq0$, the density spreads further into the lattice, with the spreading being symmetric in the Hermitian case and asymmetric in the non-Hermitian cases. This asymmetry increases both with stronger non-reciprocity (${J_L=1.00\to0.90\to0.85}$) and with stronger nonlinearity ($g=1\to2$), consistent with the interplay between non-reciprocal hopping and Kerr-induced delocalization.

\begin{figure}[t]
    \centering
    \includegraphics[width=7.5cm]{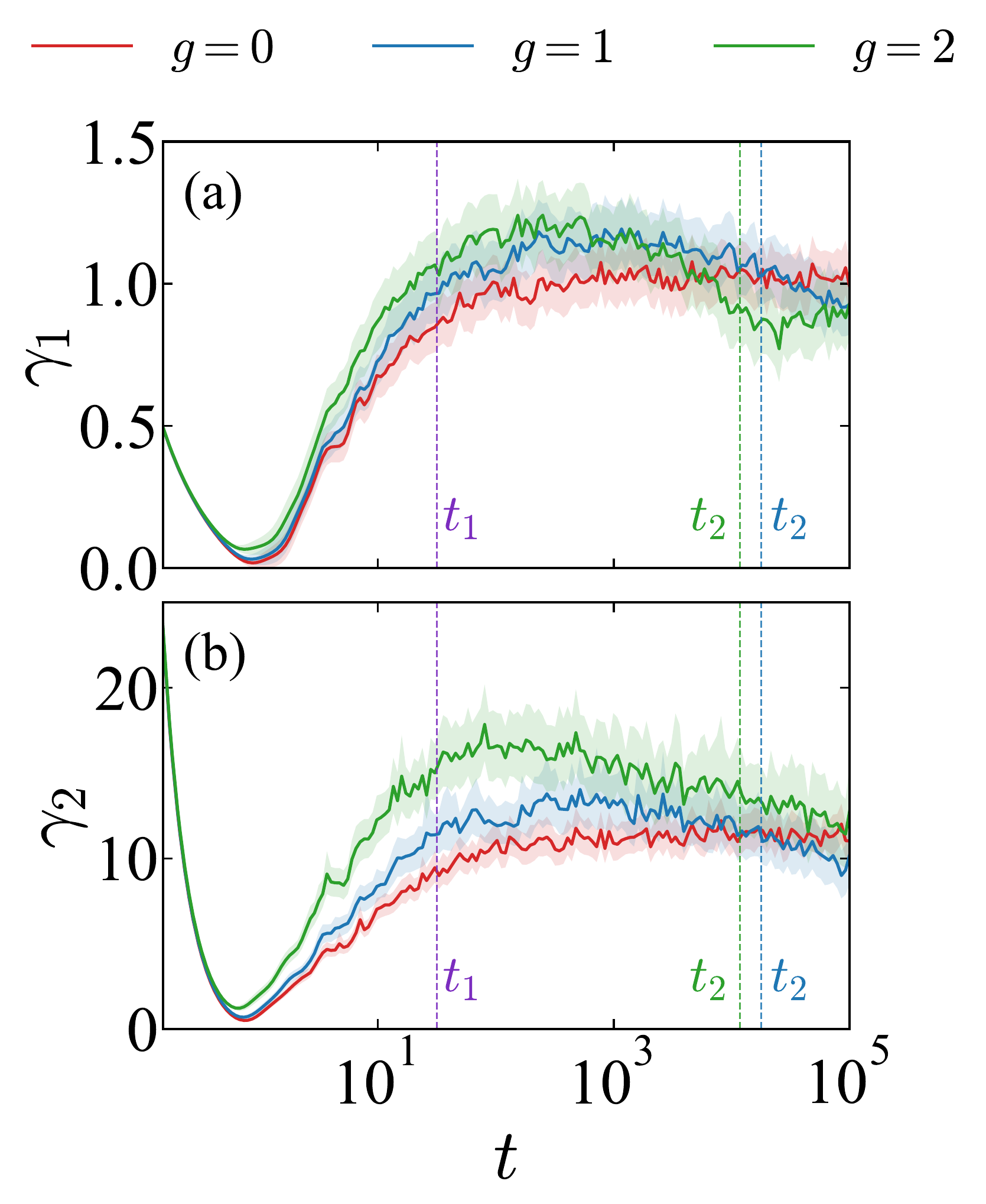}
    \caption{(a) Skewness, $\gamma_1(t)$, and (b) kurtosis,
    $\gamma_2(t)$, of the wave packet for $g=0,1,2$, using the same parameters as in Fig.~\ref{fig:center_of_mass}. Solid
    lines represent the averaged curves; shaded regions are $95\%$ bootstrap confidence intervals. The colored vertical dashed lines mark $t_1$ and $t_2$, as identified from the second-moment
    dynamics in Fig.~\ref{fig:second_moment}.}
    \label{fig:shape}
\end{figure}

There are two possibilities in the temporal evolution of the wave-packet spatial profile. It may drift in such a way that its center of mass shifts, while its overall shape remains essentially intact. In this case, the skewness, {$\gamma_1(t)$} is approximately zero. Alternatively, the wave packet may drift while simultaneously developing an asymmetric profile. Although the center of mass still shifts, the skewness becomes nonzero, revealing that the spreading is directionally biased. For asymmetric hopping ($J_R > J_L$), transport is biased towards right, and the evolving density develops a longer tail in the direction of stronger hopping. This intrinsic asymmetry results in a positive skewness. This behavior is illustrated in Fig.~\ref{fig:shape}(a). At early times, all three cases $g=0,1,2$ display a sharp peak in $\gamma_1(t)$. This behavior arises because the wave packet is initialized as a delta function, so 
the variance, $\mu_2(t)$ is vanishingly small at $t \lesssim 1$, causing the small denominator in Eq.~\eqref{eq:standardized} to amplify even a tiny asymmetry 
into a large skewness value. As the wave packet broadens and $\mu_2$ grows, the spike disappears and 
{$\gamma_1(t)$}  settles into its long-time behavior. In the linear case ($g=0$), {$\gamma_1(t)$}  increases during the transient spreading stage and subsequently saturates at a positive value, indicating that Anderson localization freezes an asymmetric profile shaped by non-reciprocal hopping. When Kerr nonlinearity is introduced ($g=1,2$), the long-time behavior changes. The same crossover time {$t_1$}, identified from the
second-moment dynamics, also marks the onset of distinct shape evolution. Up to {$t_1$}, the skewness follows a similar growth for all values of $g$. For $g=1,~2$, the skewness continues to increase beyond $t_1$, reaches a maximum value, and then decreases roughly up to $t_2$ markers. We also observe that for $g=2$ the skewness levels off beyond $t_2$.

The kurtosis, $\gamma_2(t)$ , provides complementary information on the tail structure of the density distribution, independently of its overall width. Its variation over time for the linear case is reminiscent to that of skewness, consistent with an exponentially localized profile characterized by enhanced weight in the tails as shown in Fig.~\ref{fig:shape}(b). This behavior reflects the persistence of Anderson localization, which freezes a sharply peaked distribution with pronounced decay regions. In the presence of nonlinearity, the kurtosis around $t_1$ reaches values higher than that observed in the linear case. In contrast to the skewness, which reaches a plateau for $t>t_2$, the kurtosis continues to decrease in this regime, eventually falling below the $g=0$ value.

\begin{figure}[t]
    \centering
    \includegraphics[width=\columnwidth]{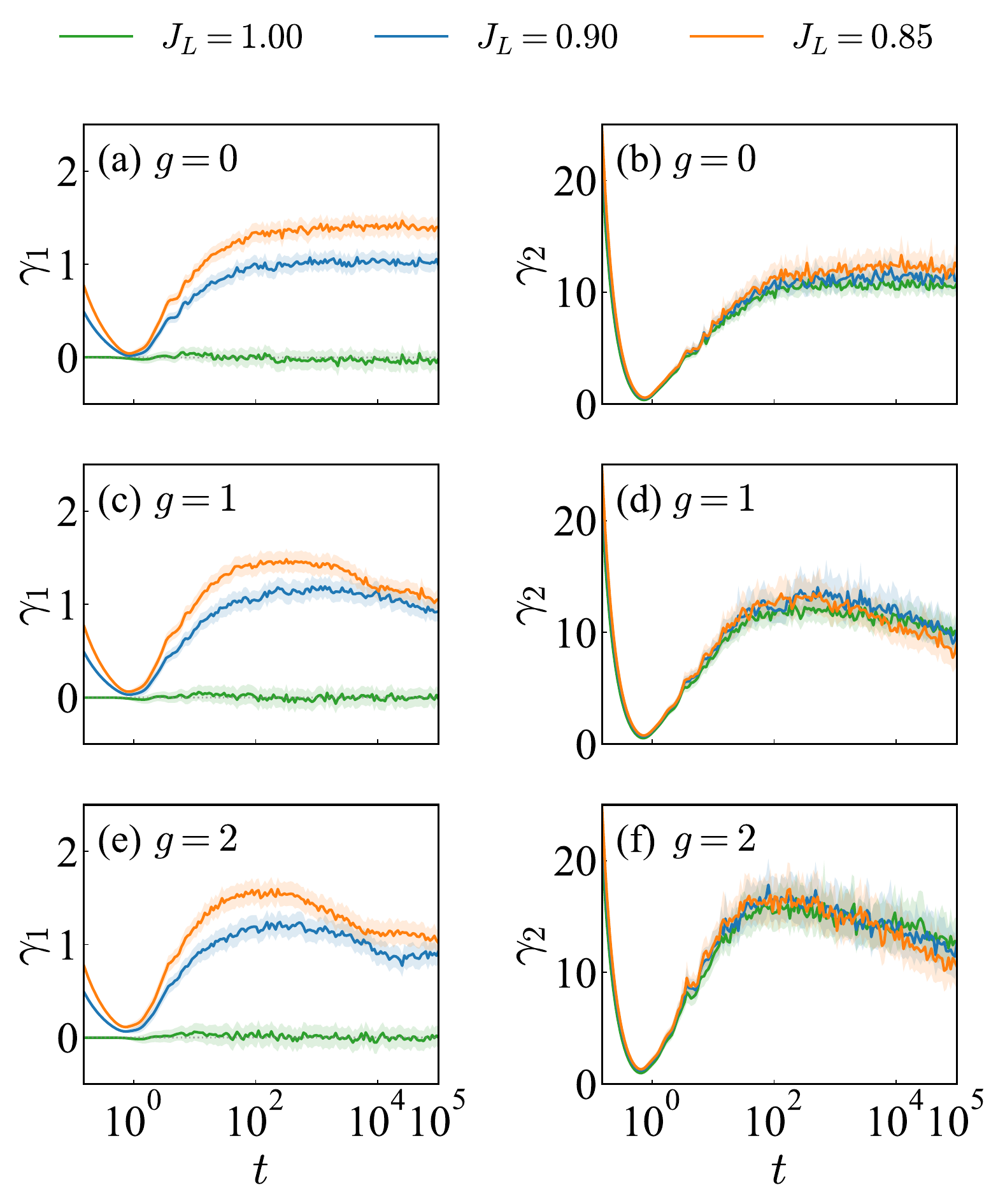}
    \caption{Skewness (left column) and kurtosis (right column) for ${g=0}$ (top row), ${g=1}$ (middle row), and ${g=2}$ (bottom row), comparing $J_L=1.00$ (Hermitian), ${J_L=0.90}$, and ${J_L=0.85}$ at ${N=3000}$, ${J_R=1.0}$, ${W=6.0}$, ${n_0=250}$. Solid lines represent the curves averaged over $R=1120$ disorder realizations; shaded regions are $95\%$ bootstrap confidence intervals.}
    \label{fig:JL-sweep}
\end{figure}

In Fig.~\ref{fig:JL-sweep}, we examine the evolution of the wave-packet profile under the simultaneous variation of non-Hermiticity ($J_L=1, 0.90, 0.85$) and Kerr nonlinearity strength ($g=0, 1, 2$), illustrating the interplay between these two physical mechanisms. As expected, in the Hermitian regime ($J_L=1$), the distribution remains symmetric (Fig.~\ref{fig:JL-sweep}(a), (c), and (e)), a behavior that persists even upon introducing nonlinearity ($g>0$). Conversely, in the linear, non-Hermitian regime, the distribution exhibits positive skewness that grows with increasing non-reciprocity ($J_L/J_R < 1$; Fig.~\ref{fig:JL-sweep}(a)). In contrast, the kurtosis dynamics reveal a distinct response (Fig.~\ref{fig:JL-sweep}(b), (d), and (f)). Comparing $g=0$ and $g=1$ demonstrates that nonlinearity alters the steady-state saturation of kurtosis, whereas non-Hermiticity exerts no discernible effect within the parameter range considered. However, at a higher nonlinearity strength ($g=2$), non-reciprocity visibly accelerates the rate of decay in kurtosis.

Taken together, the dynamics of skewness and kurtosis (Figs.~\ref{fig:shape} and \ref{fig:JL-sweep}) demonstrate that nonlinear delocalization in the non-Hermitian lattice cannot be understood simply as a rescaling of the localized linear profile. Instead, nonlinearity induces a qualitative restructuring of the density distribution, reducing the intrinsic asymmetry and diminishing the relative weight of the far tails while the overall width continues to grow. Although these higher-order moments exhibit larger sample-to-sample fluctuations than the second moment, the distinction between linear localization and nonlinear delocalization remains statistically robust across disorder realizations.

\section{Conclusion}

We have investigated the long-time dynamics of an initially localized wave packet in a nonlinear Hatano-
Nelson lattice, focusing on the interplay between disorder, non-reciprocal hopping, and Kerr-type nonlinearity.
In the linear regime, strong disorder suppresses transport after a transient directional drift of the center of mass, leading to saturation of the second moment due to Anderson localization. Upon introducing Kerr nonlinearity, the dynamics qualitatively change. At early times, the wave-packet dynamics are dominated by Anderson localization, causing the initial state to undergo only slight spatial broadening. As time progresses, the Kerr nonlinearity increasingly competes with disorder-induced localization, driving the wave packet into a delocalized regime, marked by a growing second moment and a decreasing inverse participation ratio. Unlike in the Hermitian case, the delocalization is asymmetric to the direction of stronger hopping. Additionally, nonlinearity reduces the skewness relative to the linear case, while the changes in kurtosis reveal a redistribution of weight between the core and tails of the packet. This directional bias is accompanied by continuous amplitude amplification arising from the complex non-Hermitian spectrum. Consequently, the wave-packet amplitude grows with time, further enhancing the relative importance of the nonlinear term. At long times $(t>t_2)$, the nonlinear contribution becomes dominant over the disorder potential, effectively suppressing the mechanism responsible for Anderson localization. The wave packet therefore enters into a super ballistic regime $(\alpha > 2)$.

A promising platform for experimental tests is a temporal photonic lattice, where asymmetric coupling and an effective Kerr response have already been demonstrated \cite{wang2025}. Controlled site-dependent phase shifts could introduce onsite disorder, while site-resolved intensity measurements would allow the wave-packet drift, width, and total intensity to be tracked. The main challenges are maintaining the intended non-reciprocal and Kerr-like dynamics over a sufficiently long observation window and limiting the effects of loss, saturation, and imperfect disorder control. Self-trapping and delocalization phenomena at substantially longer times and higher non-reciprocity, as well as their extension to higher dimensions, offer promising directions for further studies of nonlinear non-Hermitian systems exhibiting the NHSE.

\section*{Acknowledgements}
The numerical calculations reported in this paper were partially performed at TUBITAK ULAKBIM, High Performance and Grid Computing Center (TRUBA resources). This work was supported by Air Force Office of Scientific Research (AFOSR) Grant No. FA9550261B250 and by TUBITAK under grant 124F100. C. Y. thanks TUBITAK for its support.

\end{document}